\documentclass[11pt,letterpaper]{article}
\usepackage[margin=1in]{geometry}
\usepackage{times}
\usepackage{graphicx}
\usepackage{amsmath}
\usepackage{array}
\usepackage[superscript,biblabel]{cite}
\usepackage[hidelinks]{hyperref}
\graphicspath{{figures/}}
\newcommand{\PaperTitle}{35 Millimeters of Music: A configurable audiovisual toolbox
for teaching cochlear tonotopy and nonlinearity}
\newcommand{\PaperAuthors}{Dimitra Emmanouilidou and Robert Gordon}

\newcommand{\PaperAbstract}{%
To understand how the cochlea responds to musical notes, students must
connect what they hear with where different frequencies produce the strongest
response along the cochlea. \textit{35 Millimeters of Music} is a
Python toolbox that lets instructors explore this relationship with students
through animation and sound. A schematic spiral unfolds into a 35-mm ruler.
As each note plays, the animation uses the Greenwood frequency--place
function to align a piano key with its position on the ruler. Two curves
illustrate how sensitivity differs for soft and loud tones. A separate
sequence combines two tones with a synthesized third tone to demonstrate
how to calculate the cubic distortion-product frequency. We describe how
we used Matplotlib to keep the anatomy, ruler, and keyboard aligned as the
view changes. Instructors can supply their own melodies, change the tuning
and narration, or export individual scenes. We propose classroom activities
and compare two-octave intervals in the opening of Bach's Prelude in C major. The
animation illustrates cochlear responses rather than simulating their
mechanics. We have not measured its effects on student learning.}

\title{\PaperTitle}
\author{\PaperAuthors\\Microsoft\\Redmond, WA, USA}
\date{}

\begin{document}
\maketitle
\begin{abstract}
\PaperAbstract
\end{abstract}

\section{Introduction}

To understand how the cochlea responds to sound, students need to connect
what they hear with the anatomy of the cochlea and the way it moves.
Responses to high frequencies peak near the base of the cochlea, whereas
responses to low frequencies peak closer to the apex.\cite{greenwood1961,greenwood,robles}
An anatomical illustration and a frequency-response plot can convey these ideas
separately, but their spatial correspondence must still be explained. Musical
notes provide a familiar stimulus with which to make that correspondence explicit.

Educational animations from HHMI BioInteractive and Cochlea.eu show how
the location of the strongest vibration along the basilar membrane changes
with frequency.\cite{hhmi,cochleaeu} Researchers can use computational models
in the Auditory Modeling Toolbox to simulate how the cochlea responds to
an acoustic signal.\cite{amt} GrFNNCochlea animates the simulated motion of
the basilar membrane and organ of Corti,\cite{grfnn} while CARFAC provides
tools for visualizing pitch over time.\cite{carfac} Wong's \textit{tonotopy}
repository provides a MATLAB implementation of the Greenwood frequency--place
map.\cite{wong}

In \textit{35 Millimeters of Music}, we use
familiar melodies to connect cochlear anatomy and tonotopy with what
students hear. Instructors can use the same map to explore individual notes,
musical passages, and nonlinear phenomena.

\begin{figure}[!htb]
 \centering
 \includegraphics[width=\linewidth]{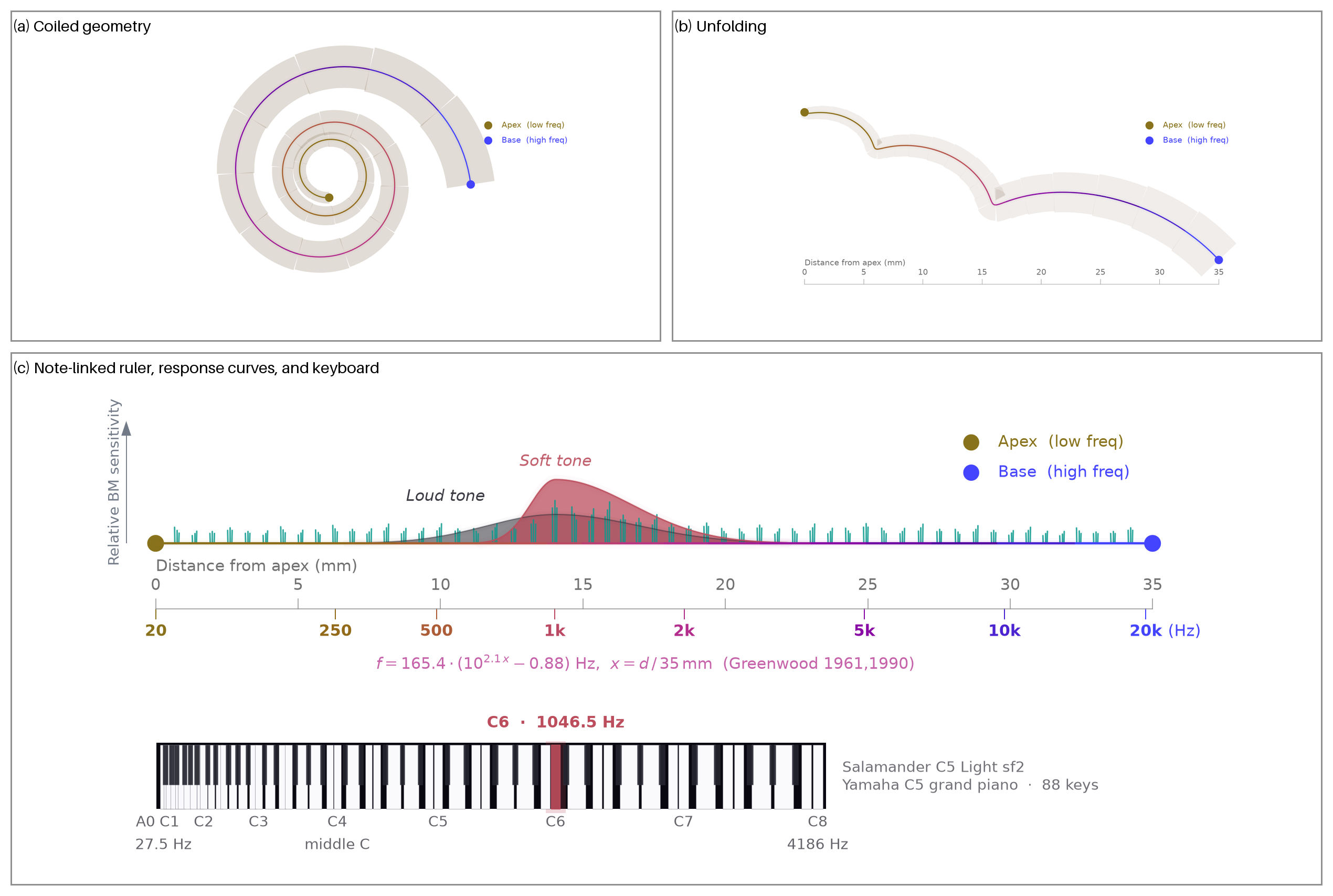}
 \caption{\label{fig:storyboard}From a coiled cochlea to a musical note.
 (a) The schematic cochlea is coiled. (b) The spiral is halfway through
 unfolding. (c) The ruler shows distance from the apex in millimeters and frequency in hertz.
 The highlighted key and the two sensitivity curves mark the fundamental
 frequency of the same note. The curves show relative sensitivity, not
 calibrated displacement. The short vertical strokes represent hair bundles.
 Gold marks the apex and blue marks the base. The camera view changes as the
 spiral unfolds, so the panels should not be used to measure anatomy.
 The frames are cropped to show the animation without the film headings.}
\end{figure}

Figure~\ref{fig:storyboard} introduces the visual
sequence: a schematic spiral unfolds into a frequency--place ruler, after which
musical notes highlight their corresponding places, keyboard keys, and
illustrative basilar-membrane sensitivity profiles. A separate sequence introduces a cubic distortion
product using two primary tones. We first created the animation for the
Acoustical Society of America's Gallery of Acoustics. We then developed
a Python toolbox that instructors can use to export the full animation
with synchronized sound as an MP4 video (the film) or to generate shorter clips.

We designed the toolbox for instructors who teach introductory acoustics,
hearing science, or the science of music. A central feature of the toolbox
is that students can follow the same cochlear locations as the spiral
unfolds into a frequency--place map. As each note plays, the animation links
the sound to a piano key and a response envelope on that same map.
Instructors can change the musical material, playback speed, and presentation
sequence to suit their teaching objectives.

We explain how we created these transitions in Matplotlib, how to
reproduce them, and how instructors might use them in class. Our focus is
on the design and implementation of the visualization and its use in
introductory acoustics education.

\section{Scientific representations and design boundaries}

\subsection{From a spiral to a frequency--place map}

We used a spiral with 2.75 turns and a nominal unfolded length of $L=35$~mm.
These dimensions do not come from measurements of an individual ear.
Unfolding lets us mark positions along the cochlea on a straight axis.
It does not simulate how tissue deforms. Colors and labels identify the
apex and base throughout the transition.
We use the Greenwood function for the human cochlea to relate position
to frequency.\cite{greenwood1961,greenwood} This relationship is approximately exponential:
\begin{equation}
 f(x)=165.4\left(10^{2.1x}-0.88\right)\ {\rm Hz},
 \qquad 0\leq x\leq 1,
 \label{eq:greenwood}
\end{equation}
where $x$ is the fraction of the cochlear length measured from the apex
toward the base. The inverse map gives the distance $d$ from the apex:
\begin{equation}
 x(f)=\frac{\log_{10}\!\left(f/(165.4\,{\rm Hz})+0.88\right)}{2.1},
 \qquad d(f)=L\,x(f).
 \label{eq:position}
\end{equation}
The ruler runs from 0~mm at the apex (left) to 35~mm at the base (right). The labels from
20~Hz to 20~kHz indicate the approximate range of human hearing. They are
neither the exact frequencies that Eq.~(\ref{eq:greenwood}) predicts at the
endpoints nor the hearing limits of a particular listener.

The keyboard supplies 88 landmarks spanning A0--C8 (approximately
27.5--4186~Hz), a subset of the wider cochlear axis. Keys use the same place map,
not uniform physical spacing. Equal temperament assigns MIDI note number $m$
the frequency
\begin{equation}
 f_m=440\,2^{(m-69)/12}\ {\rm Hz}.
 \label{eq:midi}
\end{equation}
When a note rises by an octave, its frequency doubles. Students can use
Eq.~(\ref{eq:position}) to see how far the peak moves along the cochlea
and how that distance depends on the starting pitch.

\subsection{Illustrative sensitivity envelopes}

By default, the renderer draws asymmetric Gaussian curves to illustrate
sensitivity. It does not use measured mechanical responses or apply a
gammatone filter to the audio signal. For a note of frequency $f$, the
displayed envelope is
\begin{equation}
 S(d;f)=H(f)\exp\!\left[-\frac{(d-d(f))^2}{2\sigma(d;f)^2}\right].
 \label{eq:envelope}
\end{equation}
Here, $H(f)$ determines the peak sensitivity, and $\sigma(d;f)$ controls the
width of the envelope. We use a smaller width on the apical side of the peak,
so the curve falls more steeply toward the apex than toward the base. Both
the peak height and width vary with cochlear position. We exaggerated these differences
to make them easier to see in Fig.~\ref{fig:storyboard}(c).

The curve for a soft tone is taller and narrower than the curve for a loud
tone. Here, sensitivity means basilar-membrane motion per unit of input
pressure. Near the characteristic frequency, motion can increase less than
proportionally as pressure rises.\cite{robles} A louder tone can therefore
produce more motion even though the sensitivity curve is lower. The lower
curve does not mean that outer hair cells switch off. Neither curve estimates
a measured input--output function.

The animated bundles draw attention to a region of the cochlea. Their number
and movement do not represent cell counts, cell growth, stereociliary mechanics,
or auditory-nerve activity. The envelopes do not show the phase of the
traveling wave or the time it takes to propagate.

\subsection{Visualizing cochlear distortion products}

\begin{figure}[tb]
 \centering
 \includegraphics[width=\linewidth]{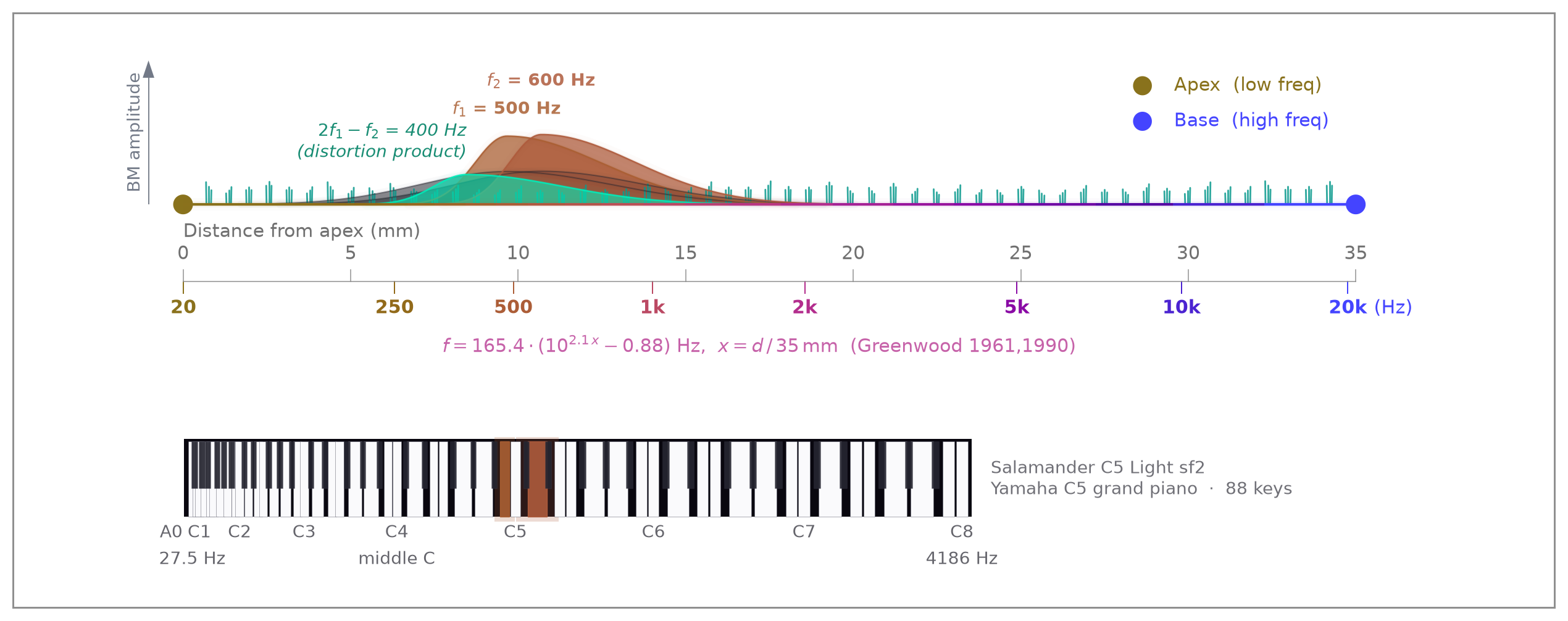}
 \caption{\label{fig:dpoae}For two tones at $f_1=500$~Hz and $f_2=600$~Hz,
 the cubic difference frequency is $2f_1-f_2=400$~Hz. The added peak shows
 where 400~Hz falls on the map, not where the cochlea generated an emission.
 The relative peak heights are illustrative and do not represent measured
 cochlear responses.
 We synthesized the 400-Hz tone for this demonstration.}
\end{figure}

When two tones enter the cochlea simultaneously, its nonlinear mechanical
response can generate additional frequency components that are absent from
the original sound. These components are known as distortion products.\cite{robles}
The two-tone sequence introduces the cubic difference frequency
\begin{equation}
 f_{\rm DP}=2f_1-f_2.
 \label{eq:dp}
\end{equation}
For example, primary tones at 500 and 600~Hz have a frequency ratio of 1.2.
Their simple difference frequency is 100~Hz, whereas the cubic difference
frequency is $2\times 500-600=400$~Hz, as illustrated in Fig.~\ref{fig:dpoae}.
The animation places an additional
envelope at the Greenwood coordinate of that frequency and introduces a
synthesized tone into the soundtrack.

The demonstration illustrates how to calculate the difference frequency.
It does not simulate nonlinear cochlear mechanics or measure the level of
an emission. To locate the source of an emission, one would also need to
consider how the sound is generated, propagates, and reflects within the
ear.\cite{shera} Hearing the added tone does not establish that
the listener's ear produced an emission. The demonstration cannot be used
for screening or diagnosis.

\section{Continuous visualization in Matplotlib}

We chose Python and Matplotlib to keep the visualization within a scientific
computing environment familiar to many acoustics researchers and educators.
The same code that evaluates the frequency--place relationship also generates
the graphical elements of the animation. This allows instructors to modify
the underlying parameters without having to recreate the corresponding
graphics in a separate animation package.

\subsection{Geometry and projection-matched overlays}

To make the transition continuous, we move each point of the spiral toward
its position on the ruler instead of switching between two plots.
The sampled spiral has coordinates
$\mathbf{r}_i$ and normalized cumulative arc-length fractions $s_i$, ordered
from base ($s=0$) to apex ($s=1$). For unfolding progress $u$, its displayed
coordinates are
\begin{equation}
 \mathbf{r}_i(u)=(1-u)\mathbf{r}_i+
 u\left(L(\tfrac12-s_i),0,0\right), \qquad 0\leq u\leq1.
 \label{eq:morph}
\end{equation}
The renderer centers the unfolded line at the origin, 17.5~mm from the
apex. The film uses this midpoint as zero. For the printed figures, we
measure distance from the apex instead: $d_i=L(1-s_i)$. This changes the
ruler labels, not the positions of the notes or response peaks.

Each point keeps its place in the sequence, so the endpoint colors and the
order of the color bands stay the same. As the spiral unfolds, the camera
angle, viewing limits, and zoom change together. The translucent casing fades
as the ruler appears [Fig.~\ref{fig:storyboard}(a)--(c)]. This interpolation
does not preserve arc length or model the mechanics of tissue deformation.
As the camera moves and the spiral unfolds, a ruler drawn at fixed screen
coordinates would drift out of alignment with the cochlea. To keep the
two-dimensional ruler aligned, we project the apex and base of the
three-dimensional spiral onto the figure in each frame.

Matplotlib's three-dimensional axes and two-dimensional overlays use different
coordinate systems.\cite{hunter} Once the camera, axes rectangle, and aspect
are set for the frame, the renderer calls \texttt{proj\_transform} from the
\texttt{proj3d} module.
The \texttt{ax.transData} transform maps the result
to pixels; the inverse of \texttt{fig.transFigure} maps pixels to figure fractions.
The renderer uses the projected endpoints to position the ruler and its
markers. Once the spiral has fully unfolded, the renderer draws a
two-dimensional colored line exactly where the three-dimensional strokes
appeared. It uses the same endpoints to align the ruler, frequency labels,
response envelopes, and keyboard.

To create the glow without an external filter, the renderer draws wide,
translucent strokes beneath a narrow colored line. It draws labels and
highlights for the active note over the background. The ruler markings
appear in stages. Rather than increasing opacity at a constant rate, we use
a smoothstep function so that each fade starts slowly, speeds up, and then
slows down again. This avoids abrupt changes at the start and end of each
fade. The software renders each frame in advance rather than responding
to user input in real time.

\subsection{Tonotopic keyboard geometry}

On a conventional piano, successive white keys are equally spaced. The
tonotopic keyboard retains the familiar pattern of black and white keys,
but each key marks the position of its note on the cochlear map. As a result,
the keys are closer together at the low-frequency end, and each successive
octave spans a greater distance toward the high-frequency end.

For each of the 88 default
notes, Eqs.~(\ref{eq:position}) and (\ref{eq:midi}) determine a key center.
An affine transformation places that center between the common figure-space
endpoints. The smaller of the two gaps to neighboring white keys determines
the width of each interior white key. The renderer uses nearby white-key
centers to size the black keys and draws them as shorter rectangles on top
of the white keys. A minimum width keeps closely spaced keys visible.

The renderer calculates the layout once. As each note plays, it changes the
opacity, key color, glow, and note label without moving the keys. Even if
an instructor retunes a melody, the keyboard still shows equal temperament.
Students can read the new frequency from the numerical label and locate it
on the continuous cochlear map by following the response peak.
For example, assigning A4 a frequency of 432~Hz instead of 440~Hz moves
the predicted peak from 9.15 to 9.05~mm from the apex. The same key lights
up, but the peak shifts about 0.10~mm toward the apex. To hear the change,
use the built-in additive synthesizer. The SoundFont renderer rounds both
frequencies to the same MIDI note.

\section{Software workflow and reproducibility}

\subsection{Scheduling, audio, and efficient export}

The command-line program calls separate modules to read the configuration,
construct the geometry, schedule events, determine what appears in each
frame, draw the scene, generate audio, and encode the film. A single timeline
keeps the sound and animation in sync. Instructors can export the start and
end of each segment in frames and seconds to align narration or select a
clip for a lecture.

The renderer can produce the full narrative, an individual phase, a frame
range, or audio alone. For example, an instructor can export just the
section on tonotopy. The renderer uses NumPy, Matplotlib, and SciPy to draw
frames on the CPU. FFmpeg encodes the video and can use hardware acceleration
for that step. Users can also save each frame as a PNG file to inspect
individual frames or resume an interrupted export. The full-resolution setting is
$3120\times1440$ pixels at 30 frames/s, but duration depends on the selected
melody and timing configuration.

When exporting directly to video, several CPU processes draw frames into a
fixed number of shared memory slots. A single FFmpeg process reads the frames
in order, so the renderer need not write PNG files to disk and read them back.
To reduce drawing time, the renderer groups lines into collections, reuses
the Agg canvas, and caches text that appears repeatedly. The software tests
whether the encoder supports the requested frame size and uses \texttt{ffprobe}
to check the dimensions, frame rate, and frame count of the finished video.

Users can generate piano sounds with the built-in additive synthesizer or
with FluidSynth and a separately obtained SoundFont such as Salamander C5
Light.\cite{salamander} In either case, the
display follows the fundamental frequency specified for each note. It does
not analyze the synthesized waveform with a filterbank. Students may therefore
hear harmonics or the decay of a previous note without seeing additional
peaks on the display.

Instructors can supply a melody as a MIDI file or an editable list of notes.
The melody must stay within A0--C8 and contain only one note at a time,
without chords or overlap. A companion configuration file lets instructors
name the melody, change its tempo without changing pitch, or assign different
frequencies to individual notes to demonstrate alternative tunings.

\subsection{Synthetic narration and soundtrack assembly}

Narration uses the Python \texttt{edge-tts} client for Microsoft Edge's online
speech service.\cite{edgetts} The supplied dialogue alternates the
\texttt{en-GB-SoniaNeural} guide and \texttt{en-GB-RyanNeural} scientist voices;
configuration controls text, voice, speaking rate, pitch, and pauses.
Before joining the speech clips, the script uses \texttt{pydub}\cite{pydub}
to adjust gain, reduce excessive peaks, position voices in stereo, and insert
silence. It matches levels using root-mean-square amplitude rather than a
standardized loudness measure such as LUFS.

Pauses between sections align the dialogue with the animation. The exported
timeline shows when each section starts and ends, but it does not adjust
the speech automatically. After changing a melody or the length of a section,
instructors should check the timing and realign or regenerate the narration
if necessary. Generating speech requires an internet connection, but saved
clips can be reused offline. The mixer leaves narration at unity gain,
reduces the music to half amplitude (approximately $-6$~dB), and applies a
limiter to prevent clipping. Instructors can also export music alone.

\subsection{Reproducibility and software availability}

The source repository for \textit{35 Millimeters of Music} is
\url{https://github.com/microsoft/35mm-of-music/}.\cite{software}
The complete audiovisual demonstration, including English captions, is
hosted as a versioned release at
\url{https://github.com/microsoft/35mm-of-music/releases/tag/v1.0.0}.
The MIT license covers the code. SoundFonts have separate licensing and
attribution requirements.

To reproduce a classroom example, use the same software version, configuration,
melody, timeline, synthesizer, and versions of the supporting tools.
For Figs.~\ref{fig:storyboard} and~\ref{fig:dpoae}, we kept the default
geometry and timing but used a white background and darker labels for print.
The software tests check numerical transformations, timing, command-line
behavior, and selected media files. They do not establish whether the
visualization accurately models cochlear physiology or improves learning.

\section{Use in acoustics education}

\subsection{A guided prediction--observation sequence}

We propose a 15--20-minute classroom activity (Table~\ref{tab:activities}).
We suggest introducing \textit{apex}, \textit{base}, and
\textit{frequency} before playing any music so that students can first
explore the map on its own. Before replaying each short clip, the instructor
asks students to predict what they will see. Afterward, students compare
their predictions with the display and explain what it can and cannot tell
them. We based the use of short clips and synchronized sound and images on
guidance from multimedia learning research.\cite{mayer}

For a 20-minute lesson, instructors could spend the first five minutes on
cochlear anatomy and tonotopy and the next five exploring individual notes
and musical intervals. They could then spend five minutes on the two-tone
demonstration and use the final five minutes to ask students where their
predictions differed from what they observed and why.

\begin{table}[!htbp]
 \centering
 \caption{\label{tab:activities}Classroom prompts and illustrative answers for the
 prediction--observation activity.}
 \medskip
 \small
 \renewcommand{\arraystretch}{1.12}
 \begin{tabular}{@{}>{\raggedright\arraybackslash}p{0.20\linewidth}
                 >{\raggedright\arraybackslash}p{0.36\linewidth}
                 >{\raggedright\arraybackslash}p{\dimexpr0.44\linewidth-4\tabcolsep\relax}@{}}
 \textbf{Concept} & \textbf{Question for students} & \textbf{Illustrative answer} \\
 \noalign{\vskip 3pt}\hline\noalign{\vskip 5pt}
 Tonotopy & Where will the peak move if the next note is an octave higher?
 & The peak will move toward the base of the cochlea. \\
 \noalign{\vskip 7pt}
 Frequency mapping & How do the intervals from 220 to 440~Hz and from 440 to 880~Hz compare?
 & Both are octaves (a 2:1 ratio), but the first spans 220~Hz and the second spans 440~Hz. \\
 \noalign{\vskip 7pt}
 Sensitivity & Why can a louder tone produce a lower sensitivity curve?
 & Motion can increase even as motion per unit pressure decreases. \\
 \noalign{\vskip 7pt}
 Nonlinearity & For $f_1=500$~Hz and $f_2=600$~Hz, what is $2f_1-f_2$?
 & The result is 400~Hz. Adding the two tones linearly does not create a 400-Hz tone. \\
 \noalign{\vskip 7pt}
 Model literacy & What do the moving bundles represent?
 & They highlight a region of the cochlea rather than showing how individual cells move. \\
 \end{tabular}
\end{table}

\subsection{A worked example: Bach's Prelude in C major}

\noindent
\begin{minipage}{\linewidth}
To slow down the opening of the toolbox's arrangement of Bach's Prelude
in C major (BWV~846), create \texttt{bach.notes} in the repository root:
\begin{verbatim}
0,500
C3
E3
G4
C5
E5
\end{verbatim}
\end{minipage}\par\bigskip
\noindent
Each note lasts 500~ms with no pause. Save this line in \texttt{bach.json} in the same folder:
\begin{verbatim}
{"title":"Bach: Opening five notes","PlaybackSpeed":1.0}
\end{verbatim}
Run the following command to render the 2.5-second phrase with its transition and ending:
{\footnotesize
\begin{verbatim}
python poc_helix_unfolding.py --melody-file bach.notes --phase dance --no-voiceover
\end{verbatim}
}
Before playing the clip, ask students which successive notes produce the
largest shift in the peak. From E3 to G4, it moves 3.98~mm toward the base.
To replay the phrase at half speed without changing pitch or peak position,
set \texttt{PlaybackSpeed} to \texttt{0.5} and rerun the command.

Now compare C3--C5 with E3--E5. Both pairs span two octaves. Do they
cover the same distance? Equation~(\ref{eq:position}) gives 6.40~mm for
C3--C5 and 6.90~mm for E3--E5. The distance depends on the starting pitch
as well as the musical interval.

\subsection{Accessibility and evaluation}

Students can use the note names, frequencies, endpoint labels, and written
questions to complete the calculations without hearing the soundtrack.
Labels and positions should convey the same information as color. Instructors
can set the volume at a comfortable level because the activity does not
involve measuring hearing thresholds or making a diagnosis.
In the companion HTML gallery, students can replay the film and musical
clips, change playback speed, and view captions for the film. The gallery
plays locally generated media offline, without a server or live sound
analysis. Instructors can offer still images and written explanations as
alternatives to the animation and should check that students can read the
captions and numerical labels and distinguish the curves in the classroom.

Learning effects have not been measured as part of this work. A future study
could compare students who watch the guided animation with students who
study still figures covering the same material. Researchers could prepare
questions in advance to test whether students can predict peak locations,
calculate frequencies, apply what they learned to a new melody, and recall
the concepts later. The study should account for students' prior experience
with music and acoustics, address accessibility needs, and obtain
institutional review and consent as appropriate.

\section{Conclusion}

\textit{35 Millimeters of Music} lets students follow a note from a piano
key to its position on an unfolded map of the cochlea. Instructors can
change the melody or narration and export individual scenes to illustrate
a particular concept. The two-tone example also gives students a reason to
ask what the animation shows and what it leaves out: they can calculate
where 400~Hz falls on the map, but the added peak cannot tell them where
an ear generates a distortion product.
By combining musical sound, cochlear anatomy, and frequency-dependent
responses in a continuous visualization, the toolbox offers instructors a
way to introduce auditory concepts without requiring students to interpret
several disconnected representations. Its configurable design also allows
instructors to adapt the same material to different musical examples,
teaching objectives, and levels of mathematical preparation.

\section*{Declaration of AI-assisted preparation}

The authors used GitHub Copilot to assist with drafting and revising the manuscript, preparing figures, and developing supporting software. The authors take full responsibility for the verified content of this work.

\end{document}